\documentclass[preprint,nonatbib]{elsarticle}

\usepackage[T1]{fontenc}
\usepackage[utf8]{inputenc}
\usepackage[english]{babel}
\usepackage{lmodern}
\usepackage{microtype}
\usepackage{csquotes}
\usepackage{amsmath,amssymb,booktabs,array}
\usepackage{graphicx}
\usepackage{tikz}
\usepackage{booktabs}
\usepackage[
    backend=biber,
    style=authoryear,
    sorting=nyt,
    maxcitenames=2,
    giveninits=true,
    uniquename=init,
    doi=true,
    isbn=false,
    url=false
]{biblatex}
\usepackage{placeins}
\usepackage{balance}
\usepackage{dblfloatfix}

\usepackage{geometry}
\newcommand{\co}{\ensuremath{\mathrm{CO_2e}}}
\newcommand{\Indicator}{\mathbb{1}}

\begin{document}

\begin{frontmatter}

% ====================================================================================================
\title{CARIBOU: A Monte Carlo framework for evaluating carbon budget allocation policies in academic travel}
% ====================================================================================================

\author[1]{Gwenol\'e Quellec\corref{cor1}\fnref{equal}}
\ead{gwenole.quellec@inserm.fr}

\author[1,2]{Mathieu Le Stum\fnref{equal}}
\ead{mathieu.lestum@univ-brest.fr}

\author[1,3]{Aziliz Guezou-Philippe}

\author[1,2]{Mostafa El Habib Daho}

\author[1]{Dimitris Visvikis}

\affiliation[1]{
    organization={LaTIM UMR 1101, Inserm},
    city={Brest},
    postcode={29200},
    country={France}
}

\affiliation[2]{
    organization={Universit\'e de Brest (UBO)},
    city={Brest},
    postcode={29200},
    country={France}
}

\affiliation[3]{
    organization={IMT Atlantique},
    city={Brest},
    postcode={29200},
    country={France}
}

\cortext[cor1]{Corresponding author}
\fntext[equal]{These authors contributed equally to this work.}
%\maketitle

% ====================================================================================================

\begin{abstract}
  Reducing emissions from academic travel requires balancing collective mobility with individual research opportunities. We introduce CARIBOU, a Monte Carlo framework for evaluating research-travel carbon-budget allocation policies under uncertain mission-prioritization behaviors. Using records of 629 missions undertaken by 115 researchers across four teams (2022--2025), we simulated 10,000 hypothetical mission-prioritization rules spanning five behavioral families and pooling fractions ranging from individual to fully shared team budgets. Budgets were calibrated to expected emissions reductions of 5--20\%, while evaluating mission preservation and the distribution of restrictions across researchers and years.

  Partial pooling generally preserved more missions than individual allowances, but extensive pooling could reduce these gains while further increasing severe individual restrictions. At a 20\% carbon-reduction target, pooling 20\% of allowances reduced median mission refusals from approximately 7.7\% to 6.3\%, while increasing severely affected traveler-years from 1.5\% to 3.8\%. Under full pooling, these indicators reached approximately 6.9\% and 5.5\%, respectively. Importantly, the benefits of pooling were unevenly distributed across personnel categories: mission refusals decreased among permanent researchers but increased among PhD students and postdoctoral researchers. Outcomes also depended substantially on the assumed prioritization behavior.

  Rather than prescribing an optimal policy, CARIBOU provides a reproducible decision-support framework for examining trade-offs between mission preservation and the distribution of individual travel restrictions, with an open-source implementation available on GitHub to facilitate reuse and adaptation by other research institutions.
\end{abstract}


\end{frontmatter}

\section{Introduction}
\label{sec:introduction}

Research relies on travel to conferences, field sites, partner institutions, training events, and collaborative meetings. These activities contribute to scientific exchange, collaboration, and career development, but their associated greenhouse-gas emissions have become an increasingly visible component of the environmental footprint of research.
Institution-level travel inventories have shown that emissions are often unevenly distributed across staff and journeys \parencite{ciers_carbon_2019,wynes_academic_2019}. Carbon-accounting frameworks adapted to research laboratories, notably GES~1point5, now make it possible to quantify these emissions using administrative activity records \parencite{mariette_open-source_2022}. Recent analyses of French research units have also shown that emissions vary with disciplinary and organizational characteristics, supporting the definition of context-specific mitigation targets \parencite{marquet_setting_2025}. Such assessments provide a basis for defining reduction objectives, while other studies suggest that achieving substantial reductions may require limiting travel volume, particularly air travel, in addition to changing transport modes \parencite{ben-ari_flight_2024}.

Measuring emissions, however, is only the first step. Once a laboratory commits to reducing its travel-related emissions, it must decide how to allocate the remaining carbon budget. A carbon budget specifies the maximum emissions that can be generated over a given period, thereby constraining which travel requests can be accommodated.
Unlike financial expenditure, the emissions associated with a mission cannot generally be reduced continuously: a proposed trip must either be authorized or refused under the assumed travel conditions. Moreover, travel demand is heterogeneous. Some researchers request many trips, while others travel only occasionally, and individual missions differ considerably in their carbon cost. Consequently, a common reduction objective can lead to very different restrictions depending on how the available budget is distributed and how competing requests are prioritized.

One fundamental organizational choice concerns the balance between individual responsibility and collective flexibility. At one extreme, each researcher receives a personal annual carbon allowance that cannot be used by colleagues. This arrangement protects individual access to the allocated resources but may leave some capacity unused while other researchers face restrictions. At the opposite extreme, allowances are fully pooled within research teams, allowing unused capacity to support missions requested by other team members. Intermediate arrangements are also possible, with part of each allowance reserved individually and the remainder made available to the team. Such mutualization may increase flexibility, but it can also change who benefits from the available resources and who bears the restrictions. Concerns about fairness and acceptability have been documented in discussions of academic air-travel restrictions \parencite{schreuer_reducing_2023}, while resource-allocation theory has long emphasized that aggregate efficiency and individual fairness need not coincide \parencite{bertsimas_price_2011}.

The consequences of these choices cannot be assessed solely by counting the missions that would be refused. For example, refusing one mission to a researcher who requests only one trip per year eliminates all their travel opportunities, whereas refusing one of ten requests has a different individual impact.
Similarly, a policy that minimizes the total number of refusals might concentrate them among a small group of
researchers. Restrictions may also accumulate across years, repeatedly affecting the same individuals. Conversely, distributing restrictions more evenly could require refusing additional missions. These considerations suggest that evaluating carbon-budget policies requires looking beyond aggregate emissions and mission counts to examine the incidence, severity, and persistence of restrictions across individual researchers. Such effects may also vary across personnel categories and mission purposes. Existing assessments of academic-travel mitigation have primarily addressed emissions and the potential of specific reduction measures \parencite{ben-ari_flight_2024}; comparatively little is known about these distributional consequences when alternative allocation policies are evaluated under the same emissions target.

A further challenge is that the consequences of a carbon budget depend not only on its structure but also on the decisions made when requests compete for limited resources. A laboratory might prioritize missions with lower emissions, preserve access for researchers who have traveled less, compensate individuals whose requests were refused in previous years, favor particular personnel categories or mission purposes, or simply process requests as they arrive.
In practice, these principles may be combined, applied inconsistently, or modified as the available budget is depleted. Crucially, administrative travel records document the missions that occurred, not the priorities that would govern decisions under a new constraint. They therefore cannot reveal which requests would have been selected, nor support a reliable probability model of hypothetical managerial decisions.
Assuming a single prioritization strategy would risk making the conclusions depend on an arbitrary and potentially unrealistic behavioral assumption.

We address this uncertainty through an exploratory statistical approach. Rather than attempting to predict how individual researchers or team leaders would behave, we systematically generate alternative, plausible rules for prioritizing travel requests and examine the resulting allocations.
This follows the principles of \emph{exploratory modeling and analysis}, in which computational experiments investigate the consequences of uncertain assumptions rather than produce a single forecast \parencite{bankes_exploratory_1993,kwakkel_exploratory_2017}.
Monte Carlo sampling allows a large number of hypothetical decision rules to be explored, while structured sampling and sensitivity analyses help assess which results depend on particular assumptions \parencite{mckay_comparison_1979,pianosi_sensitivity_2016}.
Importantly, the resulting distributions describe variation across the rules deliberately explored; they must not be interpreted as probability distributions of actual human behavior or as conventional statistical confidence intervals. The objective is to evaluate the robustness of policy comparisons to uncertainty about how travel requests would be prioritized.

We introduce CARIBOU \textit{(Carbon Allocation for Research trIps: Budget Optimization and Utilization)}, a Monte Carlo framework for evaluating carbon-budget allocation policies based on historical academic-travel records. Rather than treating individual and collective budgets as separate policies, CARIBOU explores a continuum of mutualization, parameterized by the pooling fraction $\lambda\in[0,1]$, from strictly individual allowances ($\lambda=0$) to fully pooled team budgets ($\lambda=1$), with hybrid allocations in between. By calibrating budgets to common expected carbon-reduction targets and exploring alternative mission-prioritization rules, CARIBOU enables systematic comparisons of mission preservation and the distribution of restrictions across researchers and years under uncertain governance assumptions.

% ====================================================================================================

\section{Methods}
\label{sec:methods}

% ----------------------------------------------------------------------------------------------------

\subsection{Overview of the approach}
\label{sec:design}

Reducing the carbon footprint of research travel inevitably raises questions about which missions can still take place and how restrictions are distributed among researchers. CARIBOU investigates how different budget-allocation strategies address these questions under comparable carbon-reduction objectives. The overall workflow is illustrated in Fig.~\ref{fig:caribou-overview}.

% CARIBOU methodological overview.
% In the main manuscript preamble: \usepackage{tikz}
% The TikZ libraries below are loaded by this input file.
% Insert in the manuscript body with: \input{overview.tex}
\usetikzlibrary{arrows.meta,calc,positioning}

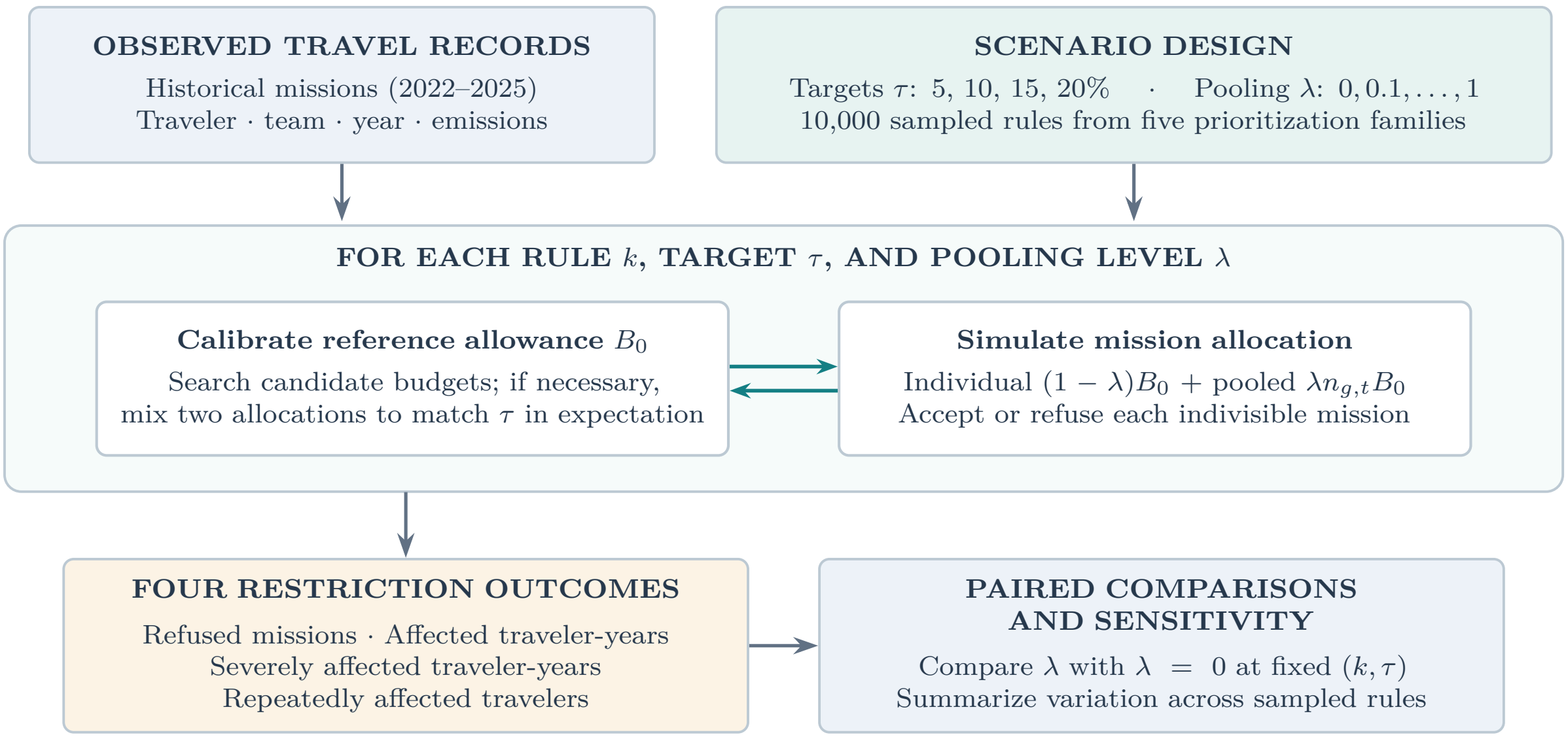
\begin{figure*}[!tbp]
\centering
\setlength{\abovecaptionskip}{6pt}
\begingroup
\definecolor{carInk}{HTML}{26384C}
\definecolor{carTeal}{HTML}{147F84}
\definecolor{carTealLight}{HTML}{E7F3F1}
\definecolor{carBlueLight}{HTML}{EDF2F8}
\definecolor{carAmber}{HTML}{A56A23}
\definecolor{carAmberLight}{HTML}{FCF3E5}
\definecolor{carGray}{HTML}{617184}
\definecolor{carLine}{HTML}{BCC9D3}
\tikzset
{
  car/base/.style={draw=carLine, line width=.75pt, rounded corners=3pt,
    inner sep=6pt, align=center, text=carInk},
  car/input/.style={car/base, fill=carBlueLight},
  car/scenario/.style={car/base, fill=carTealLight},
  car/step/.style={car/base, fill=white, line width=.8pt},
  car/outcome/.style={car/base, fill=carAmberLight},
  car/compare/.style={car/base, fill=carBlueLight},
  car/arrow/.style={-{Stealth[length=2.6mm,width=1.8mm]}, carGray, line width=1.0pt},
  car/loop/.style={-{Stealth[length=2.2mm,width=1.6mm]}, carTeal, line width=1.1pt}
}
\resizebox{\linewidth}{!}
{
\begin{tikzpicture}[font=\footnotesize]

  % 1. Observed data and experimental factors
  \node[car/input, minimum width=6.55cm, minimum height=1.63cm] (data) at (3.33,6.18)
    {\textbf{OBSERVED TRAVEL RECORDS}\\[3pt]
     Historical missions (2022--2025)\\
     Traveler $\cdot$ team $\cdot$ year $\cdot$ emissions};

  \node[car/scenario, minimum width=8.75cm, text width=8.30cm, minimum height=1.63cm] (design) at (11.63,6.18)
    {\textbf{SCENARIO DESIGN}\\[3pt]
     Targets $\tau$: 5, 10, 15, 20\% $\quad\cdot\quad$ Pooling $\lambda$: $0,0.1,\ldots,1$\\
     10,000 sampled rules from five prioritization families};

  % 2. Inner calibration / allocation loop
  \node[draw=carLine, fill=carTealLight!36, rounded corners=5pt,
        line width=.75pt, minimum width=16.33cm, minimum height=2.79cm]
        (simframe) at (7.96,3.31) {};
  \node[font=\bfseries\footnotesize, text=carInk, fill=carTealLight!36,
        inner sep=1pt] at (7.96,4.35)
        {FOR EACH RULE $k$, TARGET $\tau$, AND POOLING LEVEL $\lambda$};

  \node[car/step, text width=6.12cm, minimum width=6.62cm, minimum height=1.61cm]
      (cal) at (4.07,3.10)
    {\textbf{Calibrate reference allowance $B_0$}\\[3pt]
     Search candidate budgets; if necessary,\\
     mix two allocations to match $\tau$ in expectation};
  \node[car/step, text width=6.12cm, minimum width=6.62cm, minimum height=1.61cm]
      (alloc) at (11.85,3.10)
    {\textbf{Simulate mission allocation}\\[3pt]
     Individual $(1-\lambda)B_0$ + pooled $\lambda n_{g,t}B_0$\\
     Accept or refuse each indivisible mission};

  % Feedback loop: the budget is calibrated through repeated allocations.
  \draw[car/loop] ([yshift=3.6pt]cal.east) -- ([yshift=3.6pt]alloc.west);
  \draw[car/loop] ([yshift=-3.6pt]alloc.west) -- ([yshift=-3.6pt]cal.east);

  \draw[car/arrow] (data.south) -- (3.33,4.75);
  \draw[car/arrow] (design.south) -- (11.63,4.75);

  % 3. Scenario outcomes and paired comparisons
  \node[car/outcome, minimum width=7.05cm, text width=6.75cm, minimum height=1.75cm]
      (metrics) at (4.00,0.3)
    {\textbf{FOUR RESTRICTION OUTCOMES}\\[4pt]
     Refused missions $\cdot$ Affected traveler-years\\
     Severely affected traveler-years\\
     Repeatedly affected travelers};
  \node[car/compare, minimum width=7.05cm, text width=6.75cm, minimum height=1.75cm]
      (contrast) at (11.92,0.3)
    {\textbf{PAIRED COMPARISONS AND SENSITIVITY}\\[4pt]
     Compare $\lambda$ with $\lambda=0$ at fixed $(k,\tau)$\\
     Summarize variation across sampled rules};

  \draw[car/arrow] (4.00,1.91) -- (metrics.north);
  \draw[car/arrow] (metrics.east) -- (contrast.west);
\end{tikzpicture}
}
\endgroup
\caption
{
  \textbf{Overview of the CARIBOU experimental workflow.}
  Historical research travel is replayed across carbon-reduction targets $\tau$, budget-pooling fractions $\lambda$, and sampled prioritization rules $k$. For each configuration, reference carbon allowances $B_0$ are calibrated through repeated allocation simulations to match the target $\tau$ in expectation. Four restriction outcomes are evaluated, and paired differences across pooling fractions are summarized over sampled rules.
  Here, $n_{g,t}$ denotes the number of distinct travelers with eligible missions in team $g$ during year $t$.
  These summaries characterize sensitivity to hypothetical governance choices, rather than probabilities of real-world outcomes.
}
\label{fig:caribou-overview}
\end{figure*}

Starting from the same historical travel records, CARIBOU varies three elements: the mission-prioritization rule, the carbon-reduction target, and the fraction of individual allowances pooled within each research team. For each combination, the available carbon budget is calibrated to achieve the prescribed reduction in expectation.

The resulting allocations are then evaluated in terms of both mission preservation and the distribution of restrictions across researchers and years. By comparing pooling levels under the same decision rule and reduction target, CARIBOU examines how budget-sharing arrangements influence these outcomes. Variation across sampled rules is subsequently summarized to assess the sensitivity of the findings to governance assumptions.

% ----------------------------------------------------------------------------------------------------

\subsection{Travel dataset and carbon-emission estimates}
\label{sec:data}

The study uses administrative records of research travel undertaken by members of LaTIM, a French research unit affiliated with Inserm, the University of Western Brittany, and IMT Atlantique, between January 2022 and December 2025. The records describe individual travel legs, including traveler identifiers, dates, origins, destinations, transportation modes, research teams, and mission purposes. Related legs were aggregated into missions, potentially involving multiple transportation modes. Missions without an assigned research team and those classified exclusively as research administration were excluded before calculating emissions baselines and allocation budgets.

Carbon emissions were estimated for each travel leg using a methodology adapted from GES~1point5 \parencite{mariette_open-source_2022}. Great-circle distances between departure and destination cities were adjusted to approximate actual travel distances: 95 km were added per one-way flight segment, while multipliers of 1.2, 1.3, and 1.5 were applied to rail, road (car), and intercity coach travel, respectively. Adjusted distances were multiplied by mode-specific emission factors, distinguishing flight-distance categories and rail-service types. Round trips were counted twice, and taxi journeys included an additional factor of two to approximate empty return journeys. For car journeys recorded once per vehicle, the full vehicle emissions were attributed to the recorded mission, without division by the number of occupants. Mission emissions were obtained by summing those of their constituent legs.

Let $\mathcal{J}$ denote the set of eligible missions. Each mission $j\in\mathcal{J}$ is characterized by its carbon cost $c_j\geq0$ (kg~\co), year $t(j)$, traveler $i(j)$, and research team $g(j)$. Departure dates are retained for chronological prioritization. Personnel categories (permanent researchers, PhD students and postdocs, research support staff) and mission purposes (collaborations, conferences, seminars, teaching, visits) are retained for category-based prioritization. Missions are treated as indivisible, with fixed carbon costs and no behavioral adaptation to hypothetical restrictions. The baseline emissions, corresponding to accepting all eligible missions, are defined as
\begin{equation}
  C_0=\sum_{j\in\mathcal{J}}c_j.
  \label{eq:baseline}
\end{equation}

% ----------------------------------------------------------------------------------------------------

\subsection{Individual and pooled carbon budgets}
\label{sec:policies}

CARIBOU defines a unified budget-allocation model parameterized by the pooling fraction $\lambda\in[0,1]$.
The parameter $\lambda$ spans three allocation regimes:
\begin{itemize}
  \item $\lambda=0$ corresponds to strictly individual budgets,
  \item $\lambda=1$ to fully pooled team budgets,
  \item and intermediate values to hybrid allocations.
\end{itemize}

Each active traveler receives a nominal annual carbon allowance $B_0$ (kg~\co), divided between an individual account and a shared team reserve:
\begin{equation}
  \begin{aligned}
    B^{\mathrm{ind}}_{i,t}(\lambda) &= (1-\lambda)B_0,\\
    B^{\mathrm{pool}}_{g,t}(\lambda) &= \lambda n_{g,t}B_0,
  \end{aligned}
  \label{eq:pooling}
\end{equation}

where $n_{g,t}$ denotes the number of distinct researchers with at least one eligible mission in team $g$ during year $t$. This definition aligns the team's annual budget with the population participating in the travel-allocation process, with each active researcher contributing one reference allowance, irrespective of the number or carbon cost of their missions.

Budgets reset annually, without transfers between individuals or carry-over between years. % limitation
Within each scenario, the annual reference allowance $B_0$ has the same value across all study years, although budgets reset each year. Its value is determined separately for each combination of prioritization rule, pooling fraction, and carbon-reduction target, as detailed in Section~\ref{sec:calibration}.

For each mission, available funds are drawn first from the traveler's individual account, then from the team's shared reserve. A mission is accepted only if its entire carbon cost can be covered by the available balances and any applicable individual spending cap. Otherwise, it is refused, without preventing subsequent, less costly requests from being accepted.

The resulting allocation is represented by
\begin{equation}
  a_j\in\{0,1\},\qquad j\in\mathcal{J},
  \label{eq:acceptance}
\end{equation}

where $a_j=1$ denotes acceptance.

% ----------------------------------------------------------------------------------------------------

\subsection{Modeling mission-prioritization behavior}
\label{sec:rules}

The budget-pooling fraction $\lambda$ determines how carbon allowances are distributed, but not how competing travel requests are prioritized. CARIBOU therefore explores five hypothetical decision-making behaviors: \emph{Prioritize by emissions}, \emph{Spread travel opportunities}, \emph{Compensate past restrictions}, \emph{Prioritize by personnel and mission categories}, and \emph{Decide as requests arrive}. Following an exploratory modeling perspective \parencite{bankes_exploratory_1993}, these behaviors represent plausible assumptions about allocation decisions, rather than prescribed institutional rules or empirically estimated practices. Their parameters are sampled within predefined ranges, with equal representation of the five families.

The first four families assume that all requests for a given year are known in advance and rank missions within each team and year using priority scores, inspired by multi-criteria decision analysis \parencite{belton_multiple_2002}. The first three families use mission-emission scores and, depending on the family, individual spending or past restrictions, whereas the fourth relies on personnel and mission categories. The fifth family instead models decisions made sequentially, without knowledge of future requests.

For the first three families, mission emissions are represented by the following standardized log-emission feature:
\begin{equation}
  z_j = \frac{\log(1+c_j)-\mu_{\log c}}{\sigma_{\log c}},
  \label{eq:cost-feature}
\end{equation}

where $\mu_{\log c}$ and $\sigma_{\log c}$ are the mean and standard deviation computed across eligible missions. For sampled rule $k$, the priority of mission $j$ in year $t$ is
\begin{equation}
  q_{j,k,t} = \frac{1}{D_k}
  \left(
    \begin{aligned}
      &w_c z_j + w_p u_{i(j),k}
        + w_\varepsilon \varepsilon_{j,k} \\
      &+ \mathbb{I}_{\lambda>0}
        \left(
          w_h H_{i(j),t}
          - w_f \frac{s_{i(j),t}}{B_0}
        \right)
    \end{aligned}
  \right),
  \label{eq:score}
\end{equation}

where $D_k=|w_c|+|w_p|+|w_\varepsilon|+|w_h|+|w_f|$ (with $D_k=1$ if all weights vanish). For these three families, the terms $u_{i,k}$ and $\varepsilon_{j,k}$ are independent standard-normal random effects representing persistent traveler-specific variation and mission-specific variation, respectively. Their weights control the influence of unobserved considerations on mission priorities, and both effects are held fixed when comparing pooling fractions. The historical compensation term ($w_h$) and distributive penalty ($w_f$) are activated only when $\lambda>0$, within their respective families.

\paragraph{Prioritize by emissions.}

This family models decision-making in which mission emissions influence prioritization. The cost weight $w_c\in[-2,2]$ allows lower-emission missions to be favored (negative values) or higher-emission missions to receive greater priority (positive values), as might occur when attendance at distant international conferences is considered particularly valuable despite the associated travel emissions. Only the cost and mission-specific random components are retained ($w_p=w_h=w_f=0$).

\paragraph{Spread travel opportunities.}

This family models a preference for distributing travel opportunities across researchers, without traveler-specific or historical priority terms ($w_p=w_h=0$). When $\lambda>0$, the penalty $-w_f s_{i,t}/(D_k B_0)$ progressively reduces a traveler's priority as accepted emissions accumulate. Here, $s_{i,t}$ denotes their cumulative annual accepted emissions, and $w_f\in[0.2,3]$. Additionally, 65\% of sampled rules impose an individual annual spending cap $\kappa B_0$, with $\kappa\in[1,4]$. When $\lambda=0$, neither mechanism applies.

\paragraph{Compensate past restrictions.}

This family models decision-making that gives greater priority to researchers whose travel requests were refused in previous years. For traveler $i$, this history is summarized by the proportion of past requests refused:
\begin{equation}
  H_{i,t} =
  \begin{cases}
    \displaystyle
    \frac{\sum_{s<t}N^{\mathrm{refused}}_{i,s}}
         {\sum_{s<t}N^{\mathrm{requested}}_{i,s}},
    & \displaystyle
      \sum_{s<t}N^{\mathrm{requested}}_{i,s}>0,\\[0.8em]
    0, & \text{otherwise}.
  \end{cases}
  \label{eq:history}
\end{equation}

When $\lambda>0$, this history contributes to the priority score with weight $w_h\in[0,2]$, using refusals from completed years only. The family also allows persistent traveler-specific priorities and, in 50\% of sampled rules, an individual spending cap $\kappa B_0$, with $\kappa\in[1,4]$. The cap and historical adjustment are inactive when $\lambda=0$, and no distributive penalty is included ($w_f=0$).

\paragraph{Prioritize by personnel and mission categories.}

This family models decision-making based on the personnel category of the traveler and the purpose of the mission. Each category is assigned a priority weight sampled in $[-1,1]$, allowing different personnel and mission categories to be favored or penalized. The resulting priority score is
\begin{equation}
  q_{j,k} =
  \alpha_k v^{\mathrm{personnel}}_{c(j),k}
  + (1-\alpha_k)
    \frac{1}{\max(1,|M(j)|)}
    \sum_{m\in M(j)} v^{\mathrm{mission}}_{m,k},
  \label{eq:categorical-score}
\end{equation}
where $c(j)$ denotes the traveler's personnel category, $M(j)$ the set of mission categories associated with mission $j$, and $\alpha_k\in[0,1]$ balances their respective contributions. Weights are averaged when multiple mission categories apply; an empty set contributes zero. Missing personnel categories also contribute zero. Mission emissions, past restrictions, and individual spending do not influence priorities. Mission-specific random effects are used only to break exact ties.

\paragraph{Decide as requests arrive.}

Unlike the preceding families, sequential allocation models a decision-maker who processes travel requests as they arise, without advance knowledge of future demand. To preserve resources for later requests, part of the annual budget may initially be withheld and progressively released. The cumulative fraction released at date position $d$ is
\begin{equation}
  h(d;\rho,\eta)=1-\rho+\rho d^\eta,
  \qquad \rho\in[0,0.75],\quad\eta\in[0.5,2.5],
  \label{eq:reserve}
\end{equation}

where $d\in[0,1)$ denotes the normalized position within the calendar year. This fraction applies to both individual and shared allowances, with previously accepted spending deducted when evaluating each request. Recorded departure dates serve as proxies for actual request dates, which are unavailable.

% ----------------------------------------------------------------------------------------------------

\subsection{Exploration of the rule space}
\label{sec:sampling}

CARIBOU explores the sensitivity of allocation outcomes to hypothetical governance choices using Monte Carlo sampling. The experiment includes 10,000 decision rules, equally distributed across the five families (2,000 per family). Within each family, continuous parameters are sampled from predefined ranges using Latin hypercube sampling
\parencite{mckay_comparison_1979}.

Each sampled rule is evaluated under the same 11 pooling fractions ($\lambda=0,0.1,\ldots,1$) and four carbon-reduction targets (5\%, 10\%, 15\%, and 20\%). Traveler-specific and mission-specific random effects are generated once per rule and held fixed across all scenarios. This paired design facilitates comparisons by limiting variation unrelated to pooling, although allocation decisions and their subsequent consequences may still differ. The reference allowance $B_0$ is calibrated separately for each rule, pooling fraction, and reduction target.

The sampled parameter ranges represent plausible governance scenarios rather than empirically estimated managerial preferences. The resulting distributions therefore characterize sensitivity to hypothetical decision-making behaviors.

% ----------------------------------------------------------------------------------------------------

\subsection{Calibration to common carbon-reduction targets}
\label{sec:calibration}

To ensure meaningful comparisons, budget-allocation configurations are calibrated to common carbon-reduction targets, $\tau\in\{5,10,15,20\}\%$, relative to the baseline emissions $C_0$ (Eq.~\eqref{eq:baseline}), corresponding to accepting all eligible missions. These targets apply to aggregate emissions over the four-year study period, rather than to each year separately.

For each sampled rule $k$ and pooling fraction $\lambda$, the calibration explores different values $b$ of the annual
reference allowance $B_0$. The carbon reduction achieved with a given allowance $b$ is
\begin{equation}
  R_{k,\lambda}(b)
  =100\left(
      1-\frac{\sum_{j\in\mathcal{J}}
      c_j a_{j,k,\lambda}(b)}{C_0}
  \right),
  \label{eq:reduction}
\end{equation}

where $a_{j,k,\lambda}(b)\in\{0,1\}$ indicates whether mission $j$ is accepted under that configuration.
The allowance $B_0$ is calibrated separately for each rule, pooling fraction, and reduction target, while remaining constant across study years. Thus, configurations are compared at equal carbon reductions rather than equal nominal budgets.

Because missions are indivisible, increasing the reference allowance $B_0$ does not change accepted emissions smoothly: additional missions become feasible in discrete steps. Moreover, changes in available budgets can alter which missions are selected, making direct calibration to a prescribed reduction target difficult.
CARIBOU searches linear and geometric grids of candidate budgets, followed by local refinement, to identify two deterministic allocations with reductions $r_-\leq\tau\leq r_+$. The corresponding budget values need not be ordered in the same direction.

When neither allocation achieves the target exactly, CARIBOU introduces a hypothetical lottery between these two complete allocations. The probability of selecting the allocation with reduction $r_-$ is
\begin{equation}
  \pi=\frac{r_+-\tau}{r_+-r_-}.
  \label{eq:mixing}
\end{equation}

Consequently, the expected carbon reduction matches the target, and each restriction outcome $O_m$, for $m\in \{\mathrm{miss},\mathrm{aff},\mathrm{sev},\mathrm{rep}\}$, is evaluated consistently:
\begin{equation}
  \begin{aligned}
    \mathbb{E}[R]
        &= \pi r_- + (1-\pi)r_+ = \tau,\\
    \mathbb{E}[O_m]
        &= \pi O_{m,-} + (1-\pi)O_{m,+}.
  \end{aligned}
  \label{eq:interpolation}
\end{equation}

If a deterministic allocation achieves the target exactly, no mixing is required. Otherwise, the reported outcomes are expectations over two complete allocations, neither of which necessarily achieves the target individually.

To assess calibration precision, CARIBOU records the reduction interval $r_+-r_-$ and the deviation of the closest deterministic allocation from the target.

% ----------------------------------------------------------------------------------------------------

\subsection{Restriction outcomes}
\label{sec:metrics}

CARIBOU evaluates four complementary indicators of travel restrictions. Let $\mathcal{A}=\{(i,t):N_{i,t}>0\}$ denote the set of active traveler-years, where $N_{i,t}$ is the number of eligible missions requested by traveler $i$ in year $t$.
For a given allocation, let $F_{i,t}$ be the number of refused missions and $L_{i,t}=F_{i,t}/N_{i,t}$ the proportion refused.

\paragraph{Refused missions.}

The proportion of eligible missions that cannot be accommodated is
\begin{equation}
    O_{\mathrm{miss}}=100\,\frac{\sum_{j\in\mathcal{J}}(1-a_j)}
                    {|\mathcal{J}|}.
    \label{eq:metric1}
\end{equation}

This measures mission preservation in quantitative terms, assigning equal importance to all missions, irrespective of the scientific value or carbon cost of individual trips.

\paragraph{Affected traveler-years.}

The proportion of active traveler-years experiencing at least one refusal is
\begin{equation}
    O_{\mathrm{aff}}=100\,\frac{
        \sum_{(i,t)\in\mathcal{A}}\Indicator\{F_{i,t}\geq1\}
    }{|\mathcal{A}|}.
    \label{eq:metric2}
\end{equation}

It measures how widely restrictions are distributed across travelers and years.

\paragraph{Severely affected traveler-years.}

A traveler-year is considered severely affected when at least a fraction $s$ of its requested missions is refused:
\begin{equation}
    O_{\mathrm{sev}}(s)=100\,\frac{
        \sum_{(i,t)\in\mathcal{A}}\Indicator\{L_{i,t}\geq s\}
    }{|\mathcal{A}|},
    \qquad s=0.5.
    \label{eq:metric3}
\end{equation}

Hereafter, $O_{\mathrm{sev}}$ denotes $O_{\mathrm{sev}}(0.5)$. The threshold is inclusive: losing one of two requested missions qualifies as severe. The denominator includes all active traveler-years, regardless of whether restrictions occur.

\paragraph{Repeatedly affected travelers.}

To capture restrictions across multiple years, let $\mathcal{T}_i=\{t:(i,t)\in\mathcal{A}\}$ and $\mathcal{I}_2=\{i:|\mathcal{T}_i|\geq2\}$.
The proportion of eligible travelers experiencing refusals in at least two distinct years is
\begin{equation}
    O_{\mathrm{rep}}=100\,\frac{
        \sum_{i\in\mathcal{I}_2}
        \Indicator\left\{
            \sum_{t\in\mathcal{T}_i}
            \Indicator\{F_{i,t}\geq1\}\geq2
        \right\}
    }{|\mathcal{I}_2|}.
    \label{eq:metric4}
\end{equation}

Only travelers active in at least two study years contribute to this indicator; it is undefined if $\mathcal{I}_2$ is empty.

All four indicators are computed separately for each complete allocation before applying the calibration lottery (Eq.~\eqref{eq:interpolation}). They quantify the incidence, severity, and recurrence of travel restrictions, but are not validated measures of perceived fairness or scientific opportunity.

% ----------------------------------------------------------------------------------------------------

\subsection{Paired comparisons and sensitivity analyses}
\label{sec:analysis}

CARIBOU compares pooling fractions within each sampled rule and carbon-reduction target. For rule $k$, target $\tau$,
and outcome $m\in\{\mathrm{miss},\mathrm{aff},\mathrm{sev},\mathrm{rep}\}$, the paired difference relative to individual allocation ($\lambda=0$) is
\begin{equation}
  \Delta_{k,\tau,m}(\lambda)
    =
    \mathbb{E}[O_m\mid k,\tau,\lambda]
    -
    \mathbb{E}[O_m\mid k,\tau,0].
    \label{eq:paired}
\end{equation}

Negative values indicate fewer restrictions under pooling. Differences are calculated within each rule before taking medians across rules. Because some prioritization mechanisms and spending caps are activated only when $\lambda>0$, these comparisons capture changes in the overall allocation configuration, not the isolated effect of budget pooling. Four complementary simulation experiments are conducted.

First, we examine how mission preservation varies with pooling and carbon-reduction targets, summarizing $O_{\mathrm{miss}}$ using medians and interquartile ranges across sampled rules. We additionally examine mission refusal rates by personnel category and mission purpose, reporting their paired changes relative to $\lambda=0$ at $\lambda\in\{0.2,0.5\}$. Mission-purpose categories may overlap.

Second, we investigate how restrictions are distributed across traveler-years, distinguishing unaffected, moderately affected, and severely affected cases using $O_{\mathrm{aff}}$ and $O_{\mathrm{sev}}$. We also summarize all four outcomes, including repeated restrictions across years ($O_{\mathrm{rep}}$), at $\lambda=0.5$, together with their paired changes relative to $\lambda=0$.

Third, we assess sensitivity to hypothetical prioritization behaviors by comparing the median paired changes in severe restrictions ($O_{\mathrm{sev}}$) across the five rule families, at $\lambda\in\{0.2,0.5,1\}$.

Fourth, we investigate the trade-off between mission preservation and severe travel restrictions through
\begin{equation}
  \begin{aligned}
    G_\tau(\lambda)
        &= -\operatorname{median}_k
           \Delta_{k,\tau,\mathrm{miss}}(\lambda),\\
    S_\tau(\lambda)
        &= \operatorname{median}_k
           \Delta_{k,\tau,\mathrm{sev}}(\lambda).
  \end{aligned}
  \label{eq:tradeoff}
\end{equation}

Here, $G_\tau$ measures additional missions preserved per 100 requests, whereas $S_\tau$ measures additional severely affected traveler-years per 100 active traveler-years, both relative to $\lambda=0$.
The two coordinates are summarized separately, so their joint values do not necessarily correspond to individual feasible allocations or Pareto fronts.

Distributions across sampled rules characterize sensitivity to hypothetical decision-making behaviors, rather than statistical uncertainty or the likelihood of real-world outcomes. Calibration diagnostics include the reduction interval between bracketing allocations and the deviation of the closest deterministic allocation from the target. Intervals exceeding 2 percentage points are flagged, without automatic exclusion.

% ====================================================================================================

\section{Results}
\label{sec:results}

% ----------------------------------------------------------------------------------------------------

\subsection{Dataset characteristics}
\label{sec:results-dataset}

\begin{figure*}[!tbp]
  \centering
  \includegraphics[width=\textwidth]{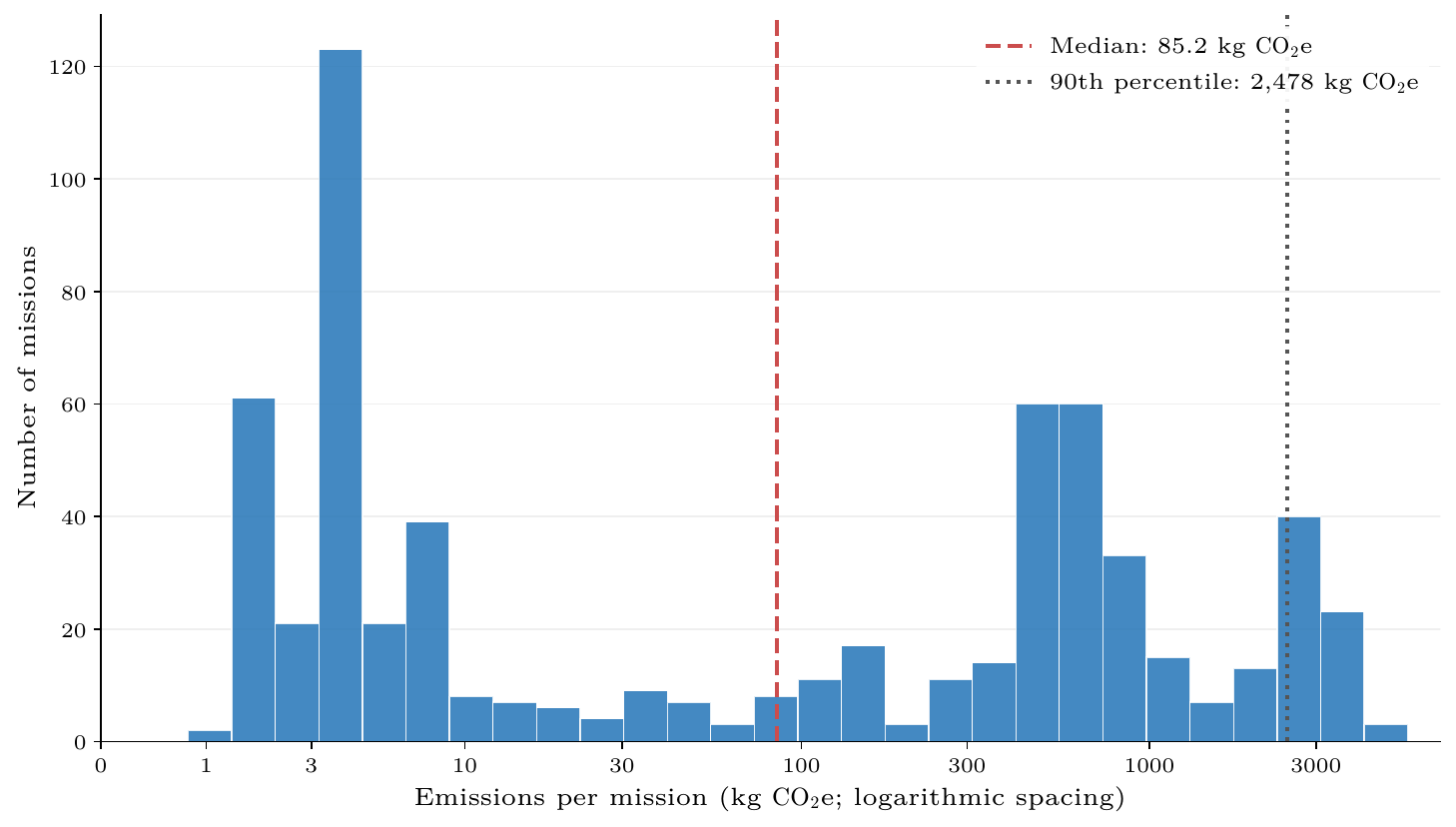}
  \caption
  {
    \textbf{Distribution of carbon emissions per mission.}
    Histogram of estimated emissions across eligible research travel missions, using logarithmically spaced bins. Dashed and dotted lines indicate the median and 90th percentile, respectively.
  }
  \label{fig:emissions-histogram}
\end{figure*}

Table~\ref{tab:dataset} summarizes the research travel dataset in terms of missions, active travelers, research teams, and associated carbon emissions. Figure~\ref{fig:emissions-histogram} shows the distribution of emissions per mission, revealing three apparent peaks at approximately 4 kg, 500 kg, and 3,000 kg CO$_2$e. These correspond roughly to a Brest–Paris round trip by train, a Paris–Warsaw round-trip flight, and a Paris–Johannesburg round-trip flight, respectively. The number of missions increased from 158 in 2022 to 190 in 2024, before declining to 117 in 2025. Median emissions per mission followed a different pattern, peaking at 169.7 kg CO$_2$e in 2023 and reaching 35.7 kg CO$_2$e in 2025.

% Auto-generated by describe_missions.py.
% Requires \usepackage{booktabs} in the document preamble.
\begin{table*}[!tbp]
\centering
\caption{\textbf{Characteristics of the observed research travel.} Eligible missions from 2022--2025. The total row counts distinct travelers and research teams across the full period (not sums of annual counts). There were 230 active traveler-years. Emissions refer to complete missions; the median is accompanied by its interquartile range (IQR).}
\label{tab:dataset}
\small
\setlength{\tabcolsep}{5pt}
\begin{tabular}{@{}lrrrrr@{}}
\toprule
Year & Missions & Travelers & Teams & \shortstack{Total emissions\\(t~\co)} & \shortstack{Mission emissions\\median (IQR), kg~\co} \\
\midrule
2022 & 158 & 60 & 4 & 72.2 & 47.4 (4.0--603.2) \\
2023 & 164 & 49 & 4 & 108.6 & 169.7 (4.0--775.1) \\
2024 & 190 & 68 & 4 & 107.7 & 87.4 (4.0--707.4) \\
2025 & 117 & 53 & 4 & 77.9 & 35.7 (4.0--726.0) \\
\midrule
Total & 629 & 115 & 4 & 366.5 & 85.2 (4.0--690.1) \\
\bottomrule
\end{tabular}
\end{table*}

% ----------------------------------------------------------------------------------------------------

\subsection{Mission preservation across pooling fractions}
\label{sec:results-missions}

\begin{figure*}[!tbp]
  \centering
  \setlength{\abovecaptionskip}{2pt}
  \includegraphics[width=\textwidth]{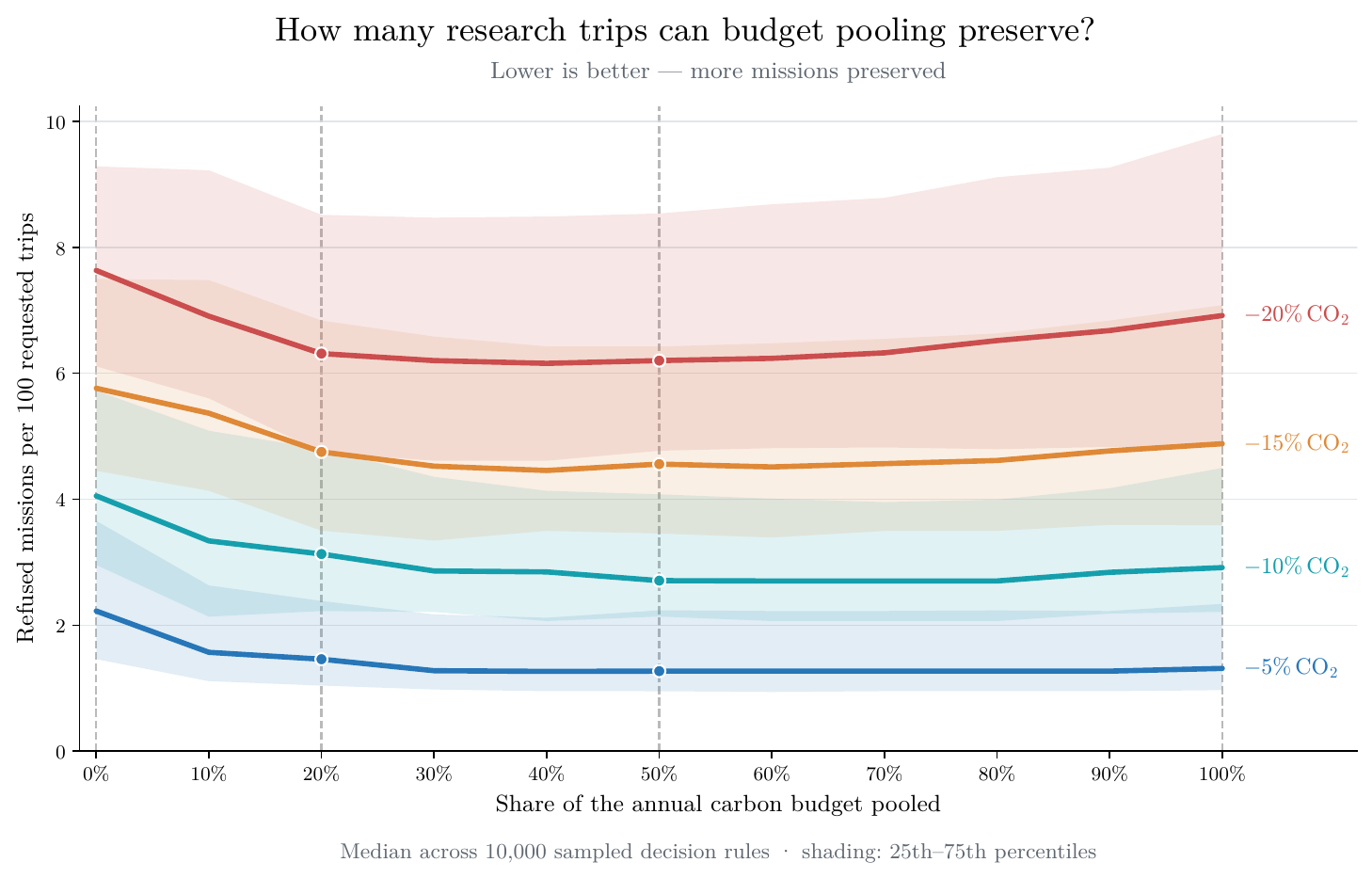}
  \caption{
    \textbf{Mission refusals under carbon-budget pooling.}
    Median refused missions per 100 requests across 10,000 sampled decision rules, for four expected carbon-reduction targets. Shaded bands indicate the 25th--75th percentiles; vertical guides mark 0\%, 20\%, 50\%, and 100\% pooling.
  }
  \label{fig:missions}
\end{figure*}

Across all four carbon-reduction targets, partial pooling reduced median mission refusals, with the largest gains generally achieved at intermediate pooling fractions (see Figure~\ref{fig:missions}). At the 20\% reduction target, refusals decreased from approximately 7.7 per 100 requests without pooling to 6.3 at $\lambda=0.2$, reaching approximately 6.2 at $\lambda=0.4$--$0.5$. Refusals then increased gradually to 6.9 under full pooling ($\lambda=1$). Similar patterns emerged at lower reduction targets, although the magnitude of the improvements varied. Higher reduction targets consistently resulted in more refusals, while the interquartile ranges indicated substantial sensitivity to the assumed prioritization rules.

% ----------------------------------------------------------------------------------------------------

\subsection{Mission preservation by personnel category and mission purpose}
\label{sec:results-breakdown}

\begin{figure*}[!tbp]
  \centering
  \includegraphics[width=\textwidth]{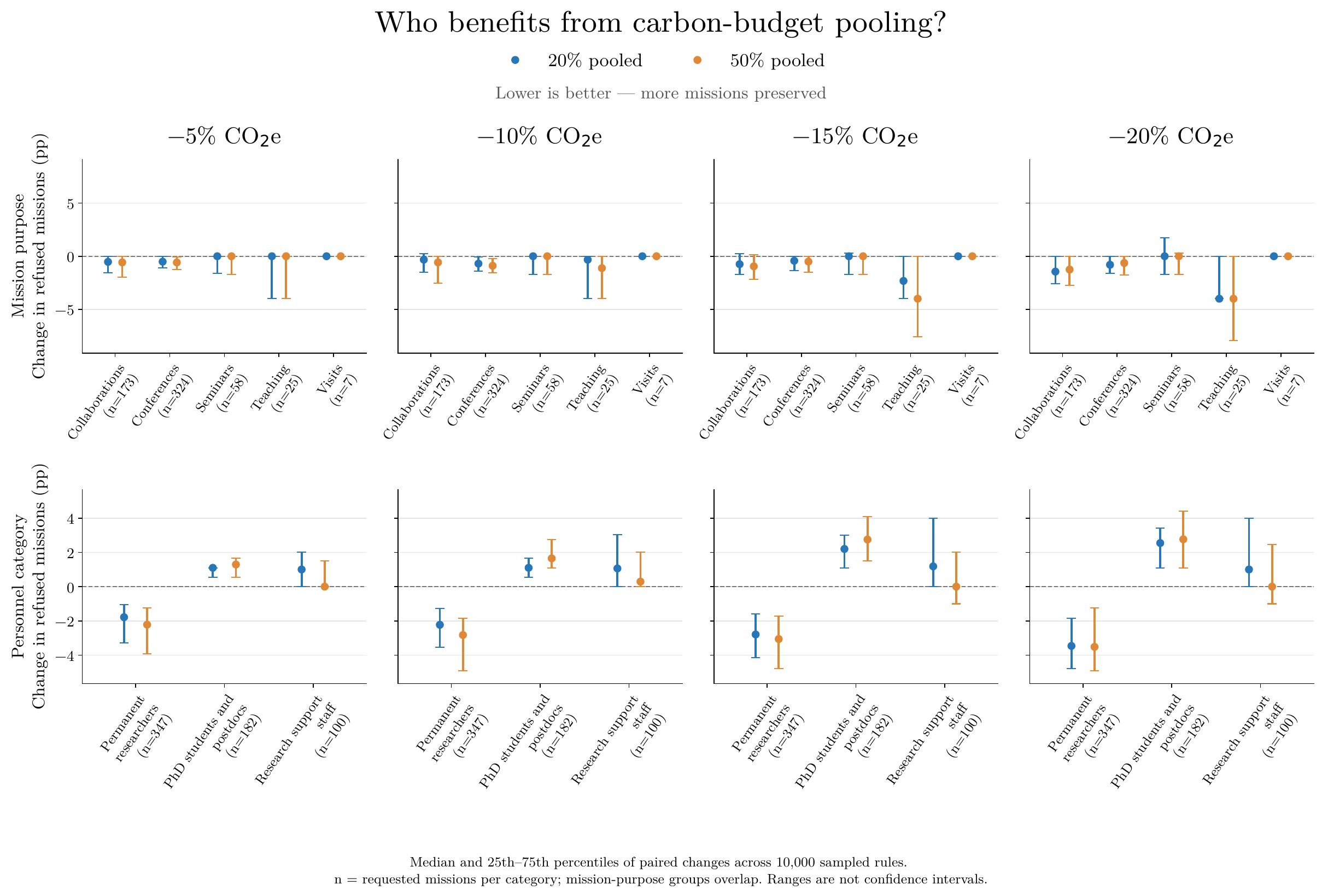}
  \caption{
    \textbf{Mission preservation by personnel category and mission purpose.}
    Median paired changes in refused missions (percentage points) relative to no pooling, across 10,000 sampled rules. Points indicate 20\% and 50\% pooling, with error bars showing the 25th--75th percentiles. Columns represent carbon-reduction targets. Negative values indicate fewer refusals. Sample sizes refer to requested missions. Mission-purpose categories may overlap; miscellaneous and unknown purposes are not displayed. Intervals are not confidence intervals.
  }
  \label{fig:mission-breakdown}
\end{figure*}

The overall improvement in mission preservation masked substantial differences between personnel categories (Figure~\ref{fig:mission-breakdown}). Across reduction targets, pooling was associated with fewer mission refusals among permanent researchers but more among PhD students and postdoctoral researchers. At the 20\% reduction target, median refusal rates increased by approximately 2.5--3 percentage points for PhD students and postdocs under 20--50\% pooling, while decreasing by approximately 3.5 percentage points for permanent researchers. Effects on research support staff were smaller and more variable.

Differences between mission purposes were less pronounced. Collaborations and conferences showed modest reductions in refusal rates, while seminars and visits were largely unaffected. Teaching missions benefited more strongly at higher reduction targets, although estimates were variable and based on relatively few missions.

% ----------------------------------------------------------------------------------------------------

\subsection{Distribution of restrictions across traveler-years}
\label{sec:results-restrictions}

\begin{figure*}[!tbp]
  \centering
  \setlength{\abovecaptionskip}{2pt}
  \includegraphics[width=\textwidth]{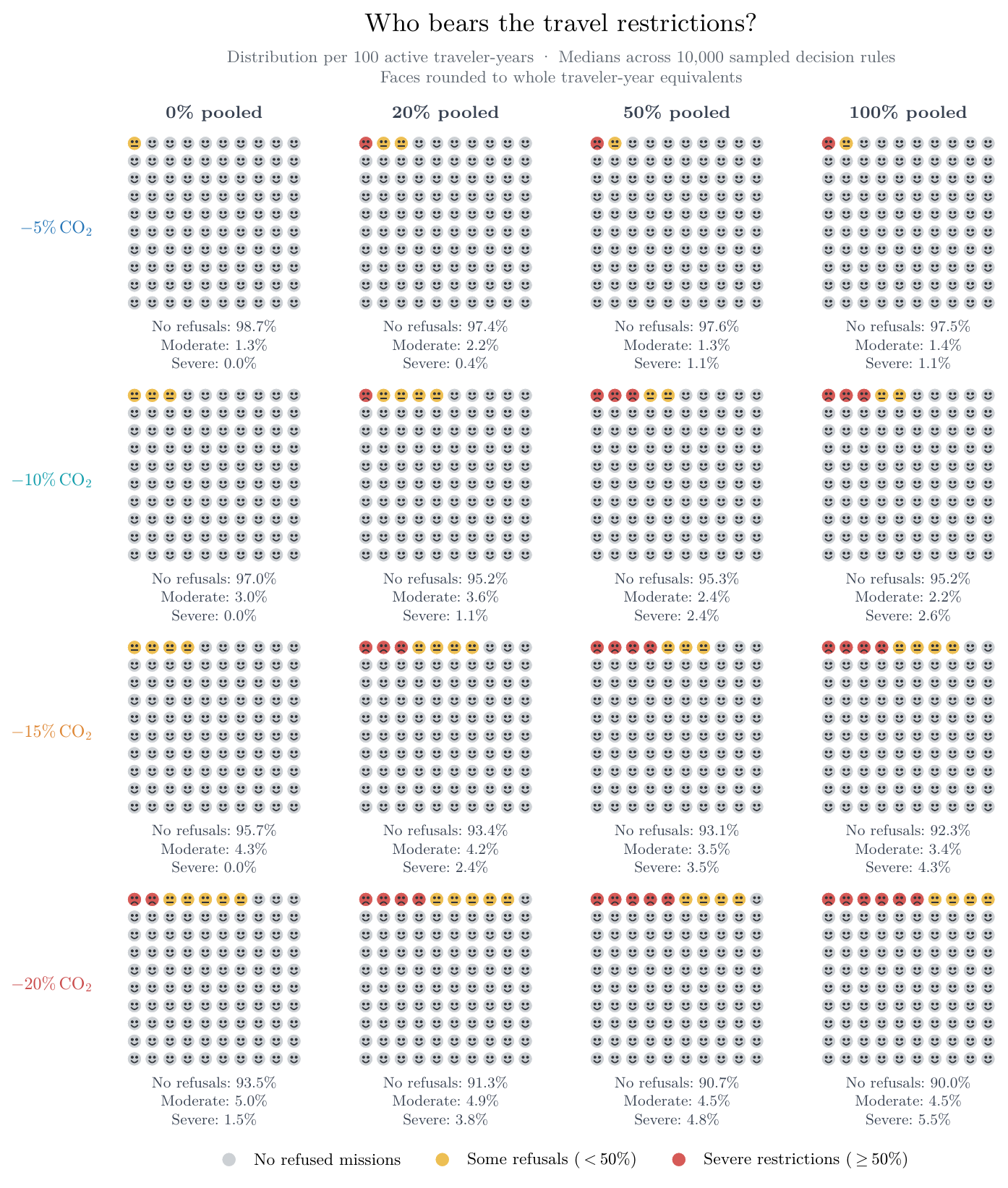}
  \caption{
    \textbf{Distribution of travel restrictions.}
    Each pictogram grid represents 100 active traveler-year equivalents for one expected carbon-reduction target (rows) and pooling fraction (columns). Gray indicates no refusals; yellow, some refusals but fewer than half of requests lost; and red, at least half lost.
    Shares are derived from medians across 10,000 sampled rules, with the moderate share calculated as the difference between median affected and severe shares. Faces represent rounded aggregate proportions, not individual travelers.
  }
  \label{fig:restrictions}
\end{figure*}

Despite preserving more missions overall, pooling consistently increased the proportion of severely affected traveler-years (Figure~\ref{fig:restrictions}). At the 20\% carbon-reduction target, this proportion rose from 1.5\% without pooling to 3.8\% at $\lambda=0.2$, 4.8\% at $\lambda=0.5$, and 5.5\% under full pooling. Meanwhile, the proportion of traveler-years without any refusals decreased from 93.5\% to 90.0\%. Similar patterns emerged across all reduction targets, indicating that improved overall mission preservation can coincide with a higher incidence of severe individual restrictions.

% ----------------------------------------------------------------------------------------------------

\subsection{Variation by prioritization behavior}
\label{sec:results-governance}

\begin{figure*}[!tbp]
  \centering
  \setlength{\abovecaptionskip}{2pt}
  \includegraphics[width=\textwidth]{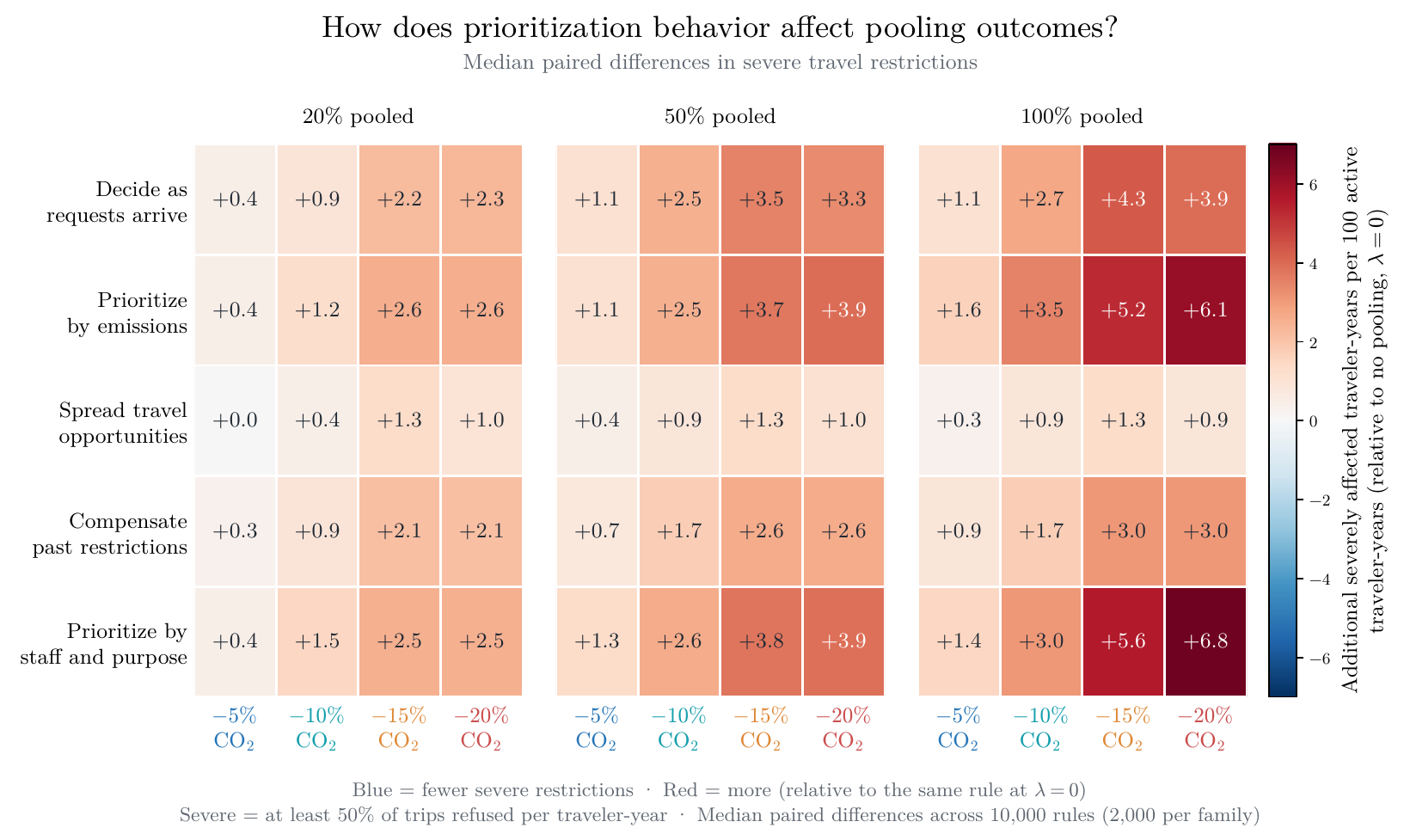}
  \caption{
    \textbf{Influence of prioritization behavior on severe travel restrictions.}
    Median paired changes in severely affected traveler-years per 100 active traveler-years relative to no pooling ($\lambda=0$), for pooling fractions of 20\%, 50\%, and 100\% (panels). Rows represent prioritization families and columns represent expected carbon-reduction targets. Red indicates an increase in severe restrictions; blue indicates a decrease. Medians are computed across 2,000 sampled rules per family.
  }
  \label{fig:governance}
\end{figure*}

The impact of pooling on severe travel restrictions varied substantially across prioritization families, particularly at higher carbon-reduction targets (Figure~\ref{fig:governance}). At the 20\% target, full pooling increased severe restrictions by 6.8 percentage points under \emph{Prioritize by personnel and mission categories} and 6.1 points under \emph{Prioritize by emissions}, compared with only 0.9 points under \emph{Spread travel opportunities}. Intermediate increases were observed under \emph{Decide as requests arrive} (3.9 points) and \emph{Compensate past restrictions} (3.0 points). These findings highlight the importance of prioritization behavior in shaping the distributional consequences of carbon-budget pooling.

% ----------------------------------------------------------------------------------------------------

\subsection{The trade-off between mission preservation and severe restrictions}
\label{sec:results-tradeoff}

\begin{figure*}[!tbp]
  \centering
  \setlength{\abovecaptionskip}{2pt}
  \includegraphics[width=\textwidth]{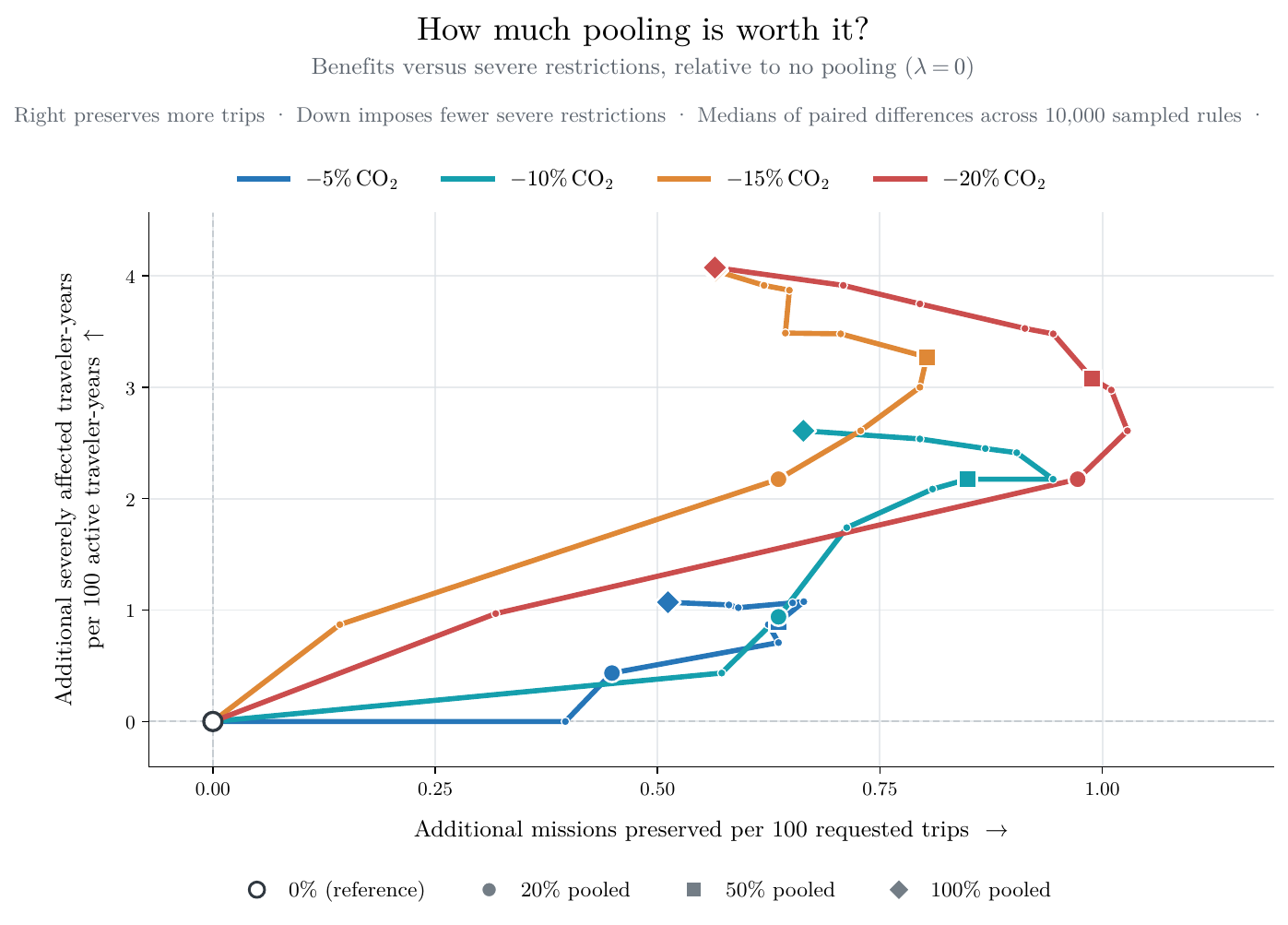}
  \caption{
    \textbf{Trade-off between mission preservation and severe travel restrictions.}
    Median paired changes relative to no pooling ($\lambda=0$), across 10,000 sampled rules. The horizontal axis shows additional missions preserved per 100 requests; the vertical axis shows additional severely affected traveler-years per 100 active traveler-years. Trajectories represent carbon-reduction targets, with symbols marking 20\%, 50\%, and 100\% pooling. Coordinates are summarized separately and do not necessarily represent realizable allocations or Pareto fronts.
  }
  \label{fig:tradeoff}
\end{figure*}

Partial pooling generally improved mission preservation, but further pooling brought diminishing benefits while severe restrictions continued to increase (Figure~\ref{fig:tradeoff}). At the 20\% carbon-reduction target, $\lambda=0.2$ preserved approximately 1.0 additional mission per 100 requests, alongside 2.2 additional severely affected traveler-years per 100. Increasing pooling to $\lambda=0.5$ provided a similar preservation gain (1.0 additional mission), while severe restrictions rose to 3.1 per 100 traveler-years. Under full pooling, mission preservation gains declined to approximately 0.6, while severe restrictions increased to 4.1. Similar patterns emerged across the four reduction targets, illustrating that extensive pooling can simultaneously reduce mission preservation and increase severe individual restrictions.

% ----------------------------------------------------------------------------------------------------

\subsection{Summary across restriction outcomes}
\label{sec:results-metrics}

Table~\ref{tab:restriction-outcomes} summarizes all four restriction indicators at 50\% pooling, across the four carbon-reduction targets, together with their median paired changes relative to no pooling. Pooling consistently reduced mission refusals (by 0.6--1.0 percentage points), while increasing severe restrictions (by 0.9--3.3 points). Its effect on repeated restrictions depended on the reduction target, shifting from a decrease of 1.6 points at the 5\% target to no change at the 10\% and 15\% targets, and an increase of 1.6 points at the 20\% target.

% Auto-generated by table_outcomes.py; do not edit the numeric values by hand.
% Requires \usepackage{booktabs} in the manuscript preamble.
\begin{table*}[!tbp]
\centering
\caption{\textbf{Travel restrictions at 50\% carbon-budget pooling.} Each entry gives the median expected restriction percentage across 10,000 sampled prioritization rules, followed in parentheses by the median within-rule paired difference (percentage points) relative to no pooling ($\lambda=0$). Positive differences indicate more restrictions. Severe restrictions correspond to losing at least 50\% of requested missions in an active traveler-year; repeated restrictions refer to refusals in at least two years among travelers active in at least two study years. Medians summarize hypothetical rules, not a probability model of actual prioritization behavior.}
\label{tab:restriction-outcomes}
\small
\setlength{\tabcolsep}{4pt}
\begin{tabular}{@{}lcccc@{}}
\toprule
\shortstack{Expected carbon\\reduction target} & \shortstack{Refused\\missions\\($O_{\mathrm{miss}}$)} & \shortstack{Affected\\traveler-years\\($O_{\mathrm{aff}}$)} & \shortstack{Severely affected\\traveler-years\\($O_{\mathrm{sev}}$)} & \shortstack{Repeatedly affected\\travelers\\($O_{\mathrm{rep}}$)} \\
\midrule
5\% & 1.3 (-0.6) & 2.4 (+1.1) & 1.1 (+0.9) & 0.0 (-1.6) \\
10\% & 2.7 (-0.8) & 4.7 (+1.7) & 2.4 (+2.2) & 1.6 (+0.0) \\
15\% & 4.6 (-0.8) & 6.9 (+2.4) & 3.5 (+3.3) & 4.8 (+0.0) \\
20\% & 6.2 (-1.0) & 9.3 (+2.8) & 4.8 (+3.1) & 8.1 (+1.6) \\
\bottomrule
\end{tabular}
\end{table*}

%\FloatBarrier

% ====================================================================================================

\section{Discussion}
\label{sec:discussion}

% ----------------------------------------------------------------------------------------------------

\subsection{Balancing collective efficiency and individual restrictions}
\label{sec:tradeoff}

Our results highlight a trade-off between preserving research missions and limiting restrictions experienced by individual travelers. Partial pooling generally reduced mission refusals, suggesting that sharing unused allowances can improve collective mobility under a fixed carbon-reduction target. However, these gains diminished at higher pooling fractions, while severe individual restrictions became more frequent. This suggests that greater flexibility in allocating carbon budgets does not necessarily translate into a more balanced distribution of travel opportunities.

These findings suggest that maximizing the number of preserved missions is not sufficient to evaluate a carbon-budget allocation policy. The distribution, severity, and persistence of restrictions also matter, particularly when the same researchers face refusals across multiple years. Moreover, the benefits of pooling were unevenly distributed across personnel categories, as discussed below. Importantly, our indicators describe these distributional outcomes without establishing that any particular allocation is intrinsically fairer.

% ----------------------------------------------------------------------------------------------------

\subsection{The importance of prioritization behavior}
\label{sec:governance}

The distributional consequences of pooling depended not only on the pooled fraction but also on how competing missions were prioritized. In particular, \emph{Spread travel opportunities} was associated with substantially smaller increases in severe restrictions than \emph{Prioritize by emissions} or \emph{Prioritize by personnel and mission categories}. At the 20\% carbon-reduction target, full pooling increased severe restrictions by 0.9, 6.1, and 6.8 percentage points under these three families, respectively. This suggests that the rules governing access to shared allowances may be as important as the degree of pooling itself.

These comparisons do not isolate the effects of individual prioritization mechanisms. The five families differ in their sampled parameters and information assumptions, and some mechanisms become active only when pooling is enabled. In particular, \emph{Decide as requests arrive} processes requests sequentially, whereas the other families assume advance knowledge of annual demand. The findings therefore reflect sensitivity to hypothetical decision-making behaviors, rather than the demonstrated effectiveness of specific allocation principles.

In practice, introducing a shared carbon budget requires transparent decisions about mission priorities, individual spending caps, compensation for previous restrictions, and the potential use of personnel categories or mission purposes in allocation decisions. These choices depend on institutional objectives and could benefit from collective deliberation, particularly given concerns about the acceptability of academic-travel restrictions \parencite{schreuer_reducing_2023}.

% ----------------------------------------------------------------------------------------------------

\subsection{Implications for research institutions}
\label{sec:implications}

CARIBOU offers research institutions a way to explore carbon-budget policies before implementing them. By comparing pooling levels under common emissions-reduction targets and alternative hypothetical prioritization behaviors, it helps identify trade-offs between mission preservation and the distribution of restrictions. Rather than prescribing an optimal policy, the framework can support collective deliberation about acceptable compromises.

Such deliberation must also consider factors beyond the current model. Mission counts do not capture scientific value, and equal travel opportunities do not necessarily imply equitable access. Academic mobility plays an important role in establishing collaborations, accessing specialized research infrastructure, securing funding, and developing scientific careers. Travel restrictions may therefore entail scientific and professional costs that are not captured by CARIBOU. Institutional decisions should account for these potential consequences, researchers' professional needs, institutional priorities, and stakeholder perspectives alongside the quantitative results. They should also consider alternative mitigation strategies and other sources of institutional emissions, notably research purchases \parencite{de_paepe_purchases_2024}, since CARIBOU evaluates allocation policies under predefined carbon-reduction targets rather than assessing whether restricting academic travel is itself the most appropriate strategy.

Previous studies have found that travel-related emissions generally increase with academic seniority, although patterns vary across disciplines \parencite{ciers_carbon_2019,wynes_academic_2019,holbling_unmasking_2023}. In this context, our finding that pooling increases mission refusals among PhD students and postdoctoral researchers is particularly concerning and highlights the need for explicit safeguards when introducing pooled carbon budgets. Although CARIBOU explores personnel-based prioritization, it does not evaluate dedicated protections for these groups. Such measures should be designed with transparent eligibility criteria and assessed for their effectiveness and consequences for other researchers.

% ----------------------------------------------------------------------------------------------------

\subsection{Limitations}
\label{sec:limitations}

Several limitations remain. First, the analysis relies on four years of travel records from a single research unit, with team sizes approximated using active travelers rather than complete staffing records. The transition to a new travel-management system in early 2025 also delayed the opening of the travel-request process, potentially contributing to fewer recorded missions that year. These factors limit the representativeness and generalizability of the findings.

Second, historically completed missions were treated as hypothetical requests, excluding unrecorded or previously refused travel. The simulations assume fixed demand and transportation choices, although actual policies could influence both. While analyses by personnel category and mission purpose reveal differences between groups, some categories contain relatively few missions, and mission counts do not capture scientific value or perceived fairness. Emission estimates also rely on approximate distances and emission factors, without propagating their uncertainty.

Third, prioritization behaviors and their parameters were hypothetical rather than empirically derived, and some mechanisms were activated only under pooling. The resulting distributions therefore characterize sensitivity to modeling assumptions, rather than isolated causal effects or probabilities of real-world outcomes. Moreover, indivisible missions required matching carbon-reduction targets in expectation through a lottery between feasible allocations. Individual realizations may deviate from the target, and this calibration procedure is not intended as a directly implementable policy.

% ====================================================================================================

\section{Conclusions}
\label{sec:conclusions}

CARIBOU highlights the importance of how carbon budgets are allocated and shared within research institutions. Across the simulated scenarios, partial pooling generally preserved more research missions than individual budgets, whereas extensive pooling offered diminishing or even reversed benefits while increasing severe individual restrictions. Pooling was also associated with fewer mission refusals among permanent researchers but more among PhD students and postdoctoral researchers. Together, these findings show that gains in collective mobility do not necessarily translate into a more balanced distribution of travel opportunities, and that both outcomes depend on the assumed prioritization behaviors.

Rather than prescribing an optimal allocation policy, CARIBOU provides a reproducible framework for exploring budget-sharing arrangements under common carbon-reduction targets. By making the consequences for both collective mobility and different groups of researchers explicit, it can support more informed and transparent institutional decisions.

% ====================================================================================================

\section*{Acknowledgments}

The authors thank H\'el\`ene Aumonnier, Isabelle Sanchez, Christelle Besnier and Alexandre Monneron for meticulously maintaining the research-travel records that made this study possible. They also thank Inserm's Ecological and Societal Transition Unit and the Sustainable Development and Social Responsibility Office of the Universit\'e de Bretagne Occidentale for their valuable advice and guidance.

% ====================================================================================================

\section*{CRediT authorship contribution statement}

\textbf{Gwenol\'e Quellec:} Conceptualization, Methodology, Software, Formal analysis, Visualization, Writing -- original draft, Writing -- review \& editing. \textbf{Mathieu Le Stum:} Conceptualization, Data curation, Methodology, Writing -- review \& editing. \textbf{Aziliz Guezou-Philippe:} Writing -- review \& editing. \textbf{Mostafa El Habib Daho:} Writing -- review \& editing. \textbf{Dimitris Visvikis:} Supervision, Writing -- review \& editing.

% ====================================================================================================

\section*{Funding}

This research did not receive any specific grant from funding agencies in the public, commercial, or not-for-profit sectors.

% ====================================================================================================

\section*{Data and code availability}

The CARIBOU software is publicly available at \url{https://github.com/gwenole-quellec/caribou} under the BSD 3-Clause License. It includes an interactive application for exploring carbon-budget allocation policies and their simulated outcomes, along with the underlying simulation framework and the scripts used to generate the figures and tables presented in this study.

To facilitate reproducibility, the framework records simulation parameters, random seeds, calibrated budgets, outcomes, and calibration diagnostics in machine-readable reports. The underlying research travel records are not publicly available due to confidentiality and privacy considerations.

% ====================================================================================================

\section*{Declaration of generative AI and AI-assisted technologies in the manuscript preparation process}

During the preparation of this work, the authors used ChatGPT (OpenAI) to assist with software development and language editing. After using this tool, the authors reviewed and edited the content as needed and take full responsibility for the content of the published article.

% ====================================================================================================

\balance
\printbibliography

\end{document}